\documentclass[prd,twocolumn,amsmath,amssymb,floatfix]{revtex4-2}

\usepackage{graphicx}
\usepackage{dcolumn}
\usepackage{bm}
\usepackage[colorlinks=true,linkcolor=blue,citecolor=blue,urlcolor=blue]{hyperref}

\newcommand{\sNN}{\ensuremath{\sqrt{s_{\rm NN}}}}
\newcommand{\pT}{\ensuremath{p_{\rm T}}}
\newcommand{\mpt}{\ensuremath{[p_{\rm T}]}}
\newcommand{\TMS}{TRENTo+MUSIC+SMASH}

\begin{document}

\title{Correlation between anisotropic flow and mean transverse momentum as a probe of nuclear deformation in light-ion collisions}

\author{Suraj Prasad$^{1}$}
\email{Suraj.Prasad@cern.ch}
\author{Aswathy Menon Kavumpadikkal Radhakrishnan$^{2}$}
\email{Aswathy.Menon@cern.ch}
\author{Raghunath Sahoo$^{2}$}
\email{Raghunath.Sahoo@cern.ch}
\author{Gergely G\'abor Barnaf\"oldi$^{1}$}
\email{barnafoldi.gergely@wigner.hun-ren.hu}
\affiliation{$^{1}$HUN-REN Wigner Research Centre for Physics, 29--33 Konkoly-Thege Mikl\'os Str., H-1121 Budapest, Hungary}
\affiliation{$^{2}$Department of Physics, Indian Institute of Technology Indore, Simrol, Indore 453552, India}

\date{\today}

\begin{abstract}
The correlation between the anisotropic flow and the event-by-event mean transverse momentum is sensitive to the correlation between the shape and the size of the initial overlap region. In this work, we study this correlation for the elliptic flow in oxygen--oxygen (OO) and neon--neon (Ne--Ne) collisions at the Large Hadron Collider, where $^{16}$O has no sizeable quadrupole deformation but a tetrahedral $\alpha$-cluster structure, and $^{20}$Ne has a large quadrupole deformation with an elongated, bowling-pin-like shape. Such a deformation is expected to reduce the correlation in central collisions. The collisions are simulated with a multiphase transport model (AMPT) and a hybrid hydrodynamic model (TRENTo + MUSIC + SMASH), using {\it ab initio} nuclear configurations from the Projected Generator Coordinate Method. In central collisions, the correlation is strongly positive in AMPT and close to zero in the hybrid model. Nevertheless, both models give a lower correlation in central Ne--Ne collisions than in OO collisions. This reduction follows that of an initial-state estimator built from the eccentricity and the transverse size of the participant nucleons and is attributed to the quadrupole deformation of $^{20}$Ne. In AMPT, the configurations from Nuclear Lattice Effective Field Theory give a similar reduction, although the structure of $^{16}$O can also affect it.
\end{abstract}

\maketitle

\section{Introduction}
\label{sec:intro}

Heavy-ion collisions at the Relativistic Heavy Ion Collider (RHIC) and the Large Hadron Collider (LHC) produce a deconfined medium of quarks and gluons, known as the quark--gluon plasma (QGP). The QGP is short-lived and undergoes rapid collective expansion and cooling~\cite{Heinz:2013th,Voloshin:2008dg,ALICE:2022wpn}. During its evolution, pressure gradients convert the spatial anisotropy of the initial collision overlap region into a momentum-space anisotropy of the final-state particle distribution. This anisotropy is quantified by the Fourier coefficients $v_n$ of the azimuthal distribution of the produced particles~\cite{Voloshin:1994mz},
\begin{equation}
\frac{\mathrm{d}N}{\mathrm{d}\varphi}\propto 1+2\sum_{n=1}^{\infty}v_n\cos\big(n(\varphi-\Psi_n)\big),
\label{eq:fourier}
\end{equation}
where $N$ is the number of particles, $\varphi$ is the azimuthal angle of a particle, $n$ is the order of the harmonic, and $\Psi_n$ is the $n$\textsuperscript{th}-order symmetry-plane angle. The elliptic ($v_2$) and triangular ($v_3$) flow follow the eccentricities $\varepsilon_2$ and $\varepsilon_3$, respectively, which quantify the elliptic and triangular shape of the initial overlap region and fluctuate from event to event~\cite{Alver:2010gr}. The size of the collision overlap region also fluctuates at a fixed multiplicity as a stochastic process. A more compact source has larger pressure gradients and, thus, gives a larger transverse momentum ($\pT$) to the produced particles~\cite{Broniowski:2009fm,Bozek:2012fw}. This is quantified by the mean transverse momentum of the particles in an event, defined as
\begin{equation}
\mpt=\frac{1}{M}\sum_{j=1}^{M}p_{{\rm T},j},
\label{eq:mpt}
\end{equation}
where $M$ is the number of selected charged particles in the event and $p_{{\rm T},j}$ is the transverse momentum of the $j$\textsuperscript{th} particle. Here and in the following, the square brackets denote the average over the particles of one event, and the angular brackets denote the average over the events of a centrality class, unless stated otherwise. Thus, $\langle\mpt\rangle$ is the event average of $\mpt$.

The correlation between the shape and the size of the initial state can therefore be studied through the correlation between $v_n^2$ and $\mpt$, which is measured with the modified Pearson correlation coefficient~\cite{Bozek:2016yoj},
\begin{equation}
\rho(v_n^2,\mpt)=\frac{\langle v_n^2\,\delta p_{\rm T}\rangle}{\sqrt{{\rm Var}(v_n^2)}\sqrt{\langle(\delta p_{\rm T})^2\rangle}}.
\label{eq:rho}
\end{equation}
Here, $\delta p_{\rm T}=\mpt-\langle\mpt\rangle$ is the deviation of $\mpt$ in an event from its event average, ${\rm Var}(v_n^2)=\langle v_n^4\rangle-\langle v_n^2\rangle^2$ is the variance of $v_n^2$, and the numerator is the covariance of $v_n^2$ and $\mpt$, ${\rm cov}(v_n^2,\mpt)$. The $\rho(v_2^2,\mpt)$ has been measured by the ATLAS and ALICE collaborations in Pb--Pb, Xe--Xe and p--Pb collisions~\cite{ATLAS:2019pvn,ALICE:2021gxt,ATLAS:2022dov} and, recently, by ALICE also in pp collisions~\cite{ALICE:2026cly}. In Pb--Pb collisions, its comparison with hydrodynamic calculations discriminates between different models of the initial state~\cite{Schenke:2020uqq,Giacalone:2020dln,ALICE:2021gxt}. It is important to note that few-particle correlations from jets and resonance decays, known as nonflow, contribute to the covariance in Eq.~\eqref{eq:rho}, especially in small systems, where they also affect the multiparticle correlators~\cite{Mallick:2026miz}. This contribution is suppressed by measuring $v_n^2$ and $\mpt$ in separate pseudorapidity ($\eta$) intervals, called subevents~\cite{Zhang:2021phk,ATLAS:2022dov}.

The $\rho(v_2^2,\mpt)$ is also sensitive to the shape of the colliding nuclei~\cite{Giacalone:2019pca,Giacalone:2020awm,Jia:2021wbq}. In central collisions of prolate nuclei, the collisions in which both nuclei have their long axes in the transverse plane (body--body) produce an elongated and large overlap region, which leads to a large $v_2$ and a small $\mpt$. In contrast to the body--body collisions, the central collisions along the long axes (tip--tip) produce a compact and nearly circular overlap region, which leads to a small $v_2$ and a large $\mpt$. The prolate deformation, therefore, reduces $\rho(v_2^2,\mpt)$ in ultra-central collisions, and the size of this reduction also depends on the triaxiality of the nucleus~\cite{Jia:2021wbq}. The STAR Collaboration has observed this effect in U--U collisions, where $\langle v_2^2\rangle$ decreases with $\mpt$ in the most central collisions and $\rho(v_2^2,\mpt)$ becomes negative in central collisions, unlike in Au--Au collisions~\cite{STAR:2024wgy}. Similarly, the ATLAS measurements in Xe--Xe and Pb--Pb collisions indicate a triaxial shape of $^{129}$Xe~\cite{ATLAS:2022dov}.

In 2025, the LHC experiments recorded oxygen--oxygen (OO) and neon--neon (Ne--Ne) collisions at a center-of-mass energy per nucleon pair of $\sNN=5.36$~TeV. The average charged-particle multiplicity in these collisions lies between those of pp and Pb--Pb collisions. The OO and Ne--Ne collisions, therefore, connect the small collision systems, such as pp and p--Pb, with the large ones, such as Pb--Pb~\cite{Brewer:2021kiv,Behera:2021zhi}. The $^{16}$O and $^{20}$Ne nuclei have comparable mass numbers but different shapes. In low-energy nuclear physics and {\it ab initio} calculations, $^{16}$O is a nearly spherical nucleus with four $\alpha$ clusters arranged in a tetrahedron, whereas $^{20}$Ne has an elongated, bowling-pin like $^{16}$O$+\alpha$ structure with a large quadrupole deformation~\cite{Freer:2017gip,Elhatisari:2017eno,Frosini:2021sxj,Giacalone:2024luz}. Previous studies in light-ion collisions have shown that an $\alpha$-clustered $^{16}$O changes the eccentricities, the anisotropic flow and its fluctuations in OO collisions compared to a Woods\,--\,Saxon $^{16}$O~\cite{Behera:2023nwj,Prasad:2024ahm,MenonKavumpadikkalRadhakrishnan:2025apq}, and the anisotropic flow in proton--oxygen and proton--carbon collisions~\cite{MenonKavumpadikkalRadhakrishnan:2024twu,MenonKavumpadikkalRadhakrishnan:2025apq}. Since the two systems have similar sizes, many model uncertainties cancel in the ratio or in the difference of an observable between Ne--Ne and OO collisions, which then isolates the effect of the nuclear shape on the initial state~\cite{Giacalone:2024luz}. The ALICE, ATLAS and CMS collaborations have measured $v_2$ and $v_3$ in OO and Ne--Ne collisions and found a larger $v_2$ in central Ne--Ne collisions, as expected from the shape of $^{20}$Ne~\cite{ALICE:2025luc,ATLAS:2025nnt,CMS:2025tga}. These measurements have also been used to constrain the compactness of the $\alpha$ clusters in $^{16}$O and $^{20}$Ne~\cite{MenonKavumpadikkalRadhakrishnan:2026tfn}. Beyond the single-harmonic flow, the symmetry-plane correlations have been studied in OO and Ne--Ne collisions as a probe of the nuclear geometry~\cite{Prasad:2026osg}.

In OO and Ne--Ne collisions, $\rho(v_n^2,\mpt)$ has been proposed as a probe of the $\alpha$-cluster compactness in $^{16}$O~\cite{YuanyuanWang:2024sgp} and of the $\alpha$-cluster configuration of $^{20}$Ne~\cite{Li:2025hae}, and the $\mpt$ fluctuations in OO collisions are found to depend on the nucleon--nucleon correlations in $^{16}$O~\cite{Zhang:2024vkh}. It has also been shown that the body--body and tip--tip configurations of $^{20}$Ne can be partly selected with the eccentricity and the transverse size of the initial state~\cite{Hansen:2026oiv}. However, these studies use a single model of the collision dynamics. In small systems, the collective response is not as well understood as in Pb--Pb collisions. It is not known whether the effect of the $^{20}$Ne shape on $\rho(v_n^2,\mpt)$ remains the same for different descriptions of the collective expansion, such as parton transport and viscous hydrodynamics, and whether it is large enough to be measured.

In this paper, we study $\rho(v_2^2,\mpt)$ in OO and Ne--Ne collisions at $\sNN=5.36$~TeV with two models based on different dynamical pictures: the string-melting version of the A Multi-Phase Transport (AMPT) model~\cite{Lin:2004en}, and the hybrid model \TMS, which combines the initial state from TRENTo (Reduced Thickness Event-by-event Nuclear Topology)~\cite{Moreland:2014oya}, viscous hydrodynamics with MUSIC (MUScl for Ion Collisions)~\cite{Schenke:2010nt} and the hadronic transport from SMASH (Simulating Many Accelerated Strongly-interacting Hadrons)~\cite{SMASH:2016zqf}. For $^{16}$O and $^{20}$Ne, we use the nuclear configurations of two {\it ab initio} methods, the Projected Generator Coordinate Method (PGCM)~\cite{Frosini:2021fjf,Frosini:2021sxj,Frosini:2021ddm} and Nuclear Lattice Effective Field Theory (NLEFT)~\cite{Lahde:2019npb,Lu:2018bat,Elhatisari:2017eno}. The same configurations are used in Refs.~\cite{Giacalone:2024luz,Prasad:2026osg}. The NLEFT configurations are used only in AMPT. In this study, we follow the kinematic selection of ALICE and its centrality estimator, the charged-particle multiplicity in the FT0C detector~\cite{ALICE:2025luc}, and $\rho(v_n^2,\mpt)$ is obtained with three pseudorapidity subevents. The $\rho(v_2^2,\mpt)$ depends on the $\pT$ and $\eta$ ranges of the particles, and in central collisions, where the effect of the nuclear deformation is expected, it also changes with the centrality estimator, as observed by ATLAS in Xe--Xe and Pb--Pb collisions~\cite{ATLAS:2022dov}. Therefore, we use only the ALICE selection, since the models are first compared with the ALICE measurements of $v_2$ and $v_3$ in OO and Ne--Ne collisions~\cite{ALICE:2025luc} and, for AMPT, of $\rho(v_2^2,\mpt)$ in Pb--Pb collisions~\cite{ALICE:2021gxt}. The effect of the $^{20}$Ne shape is then studied through the difference of $\rho(v_2^2,\mpt)$ between Ne--Ne and OO collisions. We also study the same difference for the covariance of $v_2^2$ and $\mpt$ normalized by their mean values instead of their standard deviations. This quantity is denoted by $v_{02}$~\cite{Parida:2025eqv} and is defined in Eq.~\eqref{eq:v02}. To separate the effect of the initial geometry from that of the system dynamics, both differences are compared with those of the corresponding initial-state estimators, calculated from the initial eccentricity and the transverse size of the participant nucleons~\cite{Bozek:2020drh,Jia:2021wbq}.

The paper is organized as follows. The event generation and the methodology are described in Sec.~\ref{sec:method}. The results are discussed in Sec.~\ref{sec:results} and summarized in Sec.~\ref{sec:summary}. The comparison of AMPT with the ALICE measurement in Pb--Pb collisions is given in Appendix~\ref{app:pbpb}.

\section{Event generation and methodology}
\label{sec:method}

In this section, we first describe the two models, AMPT in Sec.~\ref{sec:ampt} and \TMS{} in Sec.~\ref{sec:tms}, and the configurations of $^{16}$O and $^{20}$Ne used in them in Sec.~\ref{sec:nuclei}. The selection of the particles, the centrality, and the observables in the initial and the final state are then defined in Sec.~\ref{sec:observables}.

\subsection{A multi-phase transport model}
\label{sec:ampt}
The AMPT model provides a microscopic description of relativistic heavy-ion collisions, incorporating the initial particle production, partonic interactions, hadronization, and hadronic rescattering~\cite{Zhang:1999bd,Lin:2004en}. The initial conditions are generated using HIJING~\cite{Wang:1991hta}, which describes the production of minijet partons and excited strings. In the string-melting version of AMPT (AMPT-SM), the excited strings are first fragmented into hadrons using the Lund string fragmentation scheme. The resulting hadrons are then converted into their constituent quarks and antiquarks, which undergo partonic scatterings described by Zhang's Parton Cascade (ZPC)~\cite{Zhang:1997ej}. Following partonic freeze-out, the partons are converted into hadrons through quark coalescence~\cite{Greco:2003xt}. The subsequent hadronic rescatterings are described by A Relativistic Transport (ART) model~\cite{Li:1995pra,Li:2001xh}.

We use AMPT version v2.26t9b in the string-melting mode. The Lund string fragmentation parameters are $a=0.30$ and $b=0.15$~GeV$^{-2}$~\cite{Andersson:1983ia,Lin:2014tya}. The parton screening mass is $2.265$~fm$^{-1}$ with the strong coupling constant $\alpha_s=0.33$, which corresponds to a parton scattering cross section of 3~mb. The hadron cascade runs for 150 time steps of 0.2~fm/$c$. Nuclear shadowing, initial- and final-state radiation, and the intrinsic transverse momentum of the partons are switched on, jet quenching is switched off, and the minijet cutoff is $p_0=2$~GeV/$c$. We generated about $4\times10^7$ (PGCM) and $2\times10^7$ (NLEFT) minimum-bias AMPT events for each collision system. The correlations with $\mpt$ and the initial-state estimators are obtained from $1.2$--$1.7\times10^7$ of these events for each system and configuration.

\subsection{\TMS}
\label{sec:tms}
In the hybrid model, the initial entropy density is given by TRENTo~\cite{Moreland:2014oya}, the medium is evolved with viscous hydrodynamics in MUSIC~\cite{Schenke:2010nt,Schenke:2010rr}, the fluid is converted into hadrons with iSS~\cite{Shen:2014vra}, and the hadronic phase is described by SMASH~\cite{SMASH:2016zqf}. The parameters are taken from the maximum a posteriori values of the Bayesian calibration to p--Pb and Pb--Pb collisions in Ref.~\cite{Moreland:2018gsh}, with a nucleon substructure of six constituents of width 0.43~fm and an inelastic nucleon--nucleon cross section of 68~mb. The reduced-thickness parameter and the nucleon width are kept as $p=1$ and $w=0.5$~fm. The entropy normalization is performed by comparing with the charged-particle multiplicity in 0--5\% central OO collisions measured by CMS and ALICE~\cite{CMS:2026sai,Modak:2026ymk}. The same parameters and entropy normalization are used for Ne--Ne collisions. The hydrodynamic evolution is boost invariant (2+1D) and starts at the proper time $\tau_0=0.37$~fm/$c$ without a pre-equilibrium stage. It uses the lattice QCD equation of state~\cite{HotQCD:2014kol}, and the temperature-dependent shear and bulk viscosities of Ref.~\cite{Moreland:2018gsh}. The fluid is converted into hadrons at the energy density 0.26~GeV/fm$^3$ (temperature $T\approx151$~MeV), including the shear and bulk viscous corrections to the distribution functions. The freeze-out hypersurface of each hydrodynamic event is sampled 100 times, and every sample is evolved independently with SMASH.

We generate about $10^5$ minimum-bias hydrodynamic events for each system with PGCM nuclei. To increase the statistics in central collisions, we generate additional events in which TRENTo is restricted to the 0--12\% ($2\times10^3$ events) and 0--3\% ($1.5\times10^3$ events) most central initial states, selected by the initial entropy. All 100 samples of one hydrodynamic event share the same initial state and the same hydrodynamic evolution, and they differ only in the sampling of hadrons at the freeze-out surface and in the hadronic rescattering in SMASH. Therefore, we merge the particles of all samples of one hydrodynamic event into a single event, referred to as a super-event. Thus, one super-event corresponds to one hydrodynamic event, and the Q-vectors and $\mpt$ of Sec.~\ref{sec:observables} are calculated from all particles of the super-event. This reduces the fluctuations from the finite number of particles in one sample, so that $v_n$ and $\mpt$ are close to the values of the underlying fluid. The centrality of a super-event is obtained from its FT0C multiplicity divided by the number of samples, i.e., the mean FT0C multiplicity of one sample, with the percentiles of the minimum-bias events. The FT0C multiplicity is chosen because it is the centrality estimator of the ALICE measurements~\cite{ALICE:2025luc} and because its acceptance does not overlap with $|\eta|<0.8$ (Sec.~\ref{sec:observables}), so that the particles that define the centrality are not used for $v_n$ and $\mpt$.

\subsection{Nuclear configurations}
\label{sec:nuclei}
The PGCM and NLEFT configurations of $^{16}$O and $^{20}$Ne~\cite{Giacalone:2024luz} are generated with the Trajectum-based nucleus generator of Ref.~\cite{Loizides:2025ule}. For PGCM, the nucleon positions are sampled from the proton and neutron densities of the projected PGCM states, with the constraints of the PGCM calculation imposed on the projected states, and each nucleon is assigned to the nearest density maximum, with at most two protons and two neutrons per maximum. For NLEFT, only the configurations with positive weights are used. The projectile and target configurations are sampled independently in each event, recentered so that their center of mass is at the origin, and oriented isotropically. 

\subsection{Observables}
\label{sec:observables}
In this paper, we use charged particles with $|\eta|<0.8$ and $0.2<\pT<3$~GeV/$c$, as in the ALICE measurements~\cite{ALICE:2021gxt,ALICE:2025luc}. The centrality is determined from the charged-particle multiplicity in $-3.3<\eta<-2.1$, within the acceptance of the ALICE FT0C detector~\cite{ALICE:2025luc}. All correlators are calculated with Q-vectors as sums over distinct particles~\cite{Bilandzic:2010jr,Bilandzic:2013kga}. The Q-vector is defined as $Q_n=\sum_j \mathrm{e}^{in\varphi_j}$, where $n$ is the order of the harmonic, $\varphi_j$ is the azimuthal angle of the $j$\textsuperscript{th} particle, and the sum runs over the selected particles.

\subsubsection{Initial state}
\label{sec:obs_initial}
To relate $\rho(v_2^2,\mpt)$ to the initial state, we calculate the initial-state estimator $\rho(\varepsilon_2^2,d_\perp)$~\cite{Bozek:2020drh,Jia:2021wbq}, where $\varepsilon_2$ and $d_\perp$ are the initial-state counterparts of $v_2$ and $\mpt$, respectively. The $d_\perp$ quantifies the compactness of the overlap region and is defined as follows~\cite{Jia:2021qyu},
\begin{equation}
d_\perp=\sqrt{\frac{N_{\rm part}}{S_\perp}},
\label{eq:dperp}
\end{equation}
where $N_{\rm part}$ is the number of participant nucleons and $S_\perp$ is the transverse area over which the participant nucleons are distributed. Thus, $d_\perp^2$ is proportional to the number of participants per unit transverse area, and $1/d_\perp$ is proportional to the average transverse distance between neighboring participants. For a given $N_{\rm part}$, a smaller $S_\perp$ means a smaller distance between the participants and, thus, a larger $d_\perp$. Since $S_\perp$ also grows with $N_{\rm part}$, a small area can mean either a compact overlap region or only a few participants. The ratio $N_{\rm part}/S_\perp$ separates these two cases, and $d_\perp$ is large only when the participants are densely packed.

The $d_\perp$ is connected to $\mpt$ through the expansion of the medium. At a fixed multiplicity, i.e., for a similar total entropy, a larger $d_\perp$ corresponds, on average, to a smaller and denser source with larger pressure gradients. These drive a stronger radial expansion and give a larger $\pT$ to the produced particles~\cite{Broniowski:2009fm,Bozek:2012fw,Schenke:2020uqq}. Therefore, an event with a larger $d_\perp$ is expected to have a larger $\mpt$.

The eccentricity and the area are calculated from the transverse positions $(x,y)=(r\cos\phi,r\sin\phi)$ of the participant nucleons relative to their center of mass as follows,
\begin{equation}
\varepsilon_2=\frac{|\langle r^2\mathrm{e}^{2i\phi}\rangle|}{\langle r^2\rangle},\qquad S_\perp=\sqrt{\langle x^2\rangle\langle y^2\rangle-\langle xy\rangle^2},
\label{eq:initial}
\end{equation}
where the angular brackets denote the average over the participants of one event, and $S_\perp$ is defined up to a constant factor, which does not change the correlation coefficient. For $S_\perp$, each participant is smeared with a Gaussian of width $\sigma=0.5$~fm, the nucleon width in TRENTo, which replaces $S_\perp^2$ by $S_\perp^2+\sigma^2\langle r^2\rangle+\sigma^4$. Without this smearing, events with a few nearly aligned participants have $S_\perp\approx0$ and dominate the correlation. The participants are the inelastically interacting nucleons: those of HIJING in AMPT and the TRENTo participants in \TMS. The $\rho(\varepsilon_2^2,d_\perp)$ is then the Pearson correlation coefficient between $\varepsilon_2^2$ and $d_\perp$, calculated with the same events and FT0C centrality classes as $\rho(v_2^2,\mpt)$, as follows,
\begin{equation}
\rho(\varepsilon_2^2,d_\perp)=\frac{{\rm cov}(\varepsilon_2^2,d_\perp)}{\sqrt{{\rm Var}(\varepsilon_2^2)\,{\rm Var}(d_\perp)}},
\label{eq:rhoeps}
\end{equation}
where
\begin{equation}
{\rm cov}(\varepsilon_2^2,d_\perp)=\langle\varepsilon_2^2\,d_\perp\rangle-\langle\varepsilon_2^2\rangle\langle d_\perp\rangle,
\label{eq:coveps}
\end{equation}
and ${\rm Var}(X)=\langle X^2\rangle-\langle X\rangle^2$. Unlike in Eq.~\eqref{eq:initial}, the angular brackets here denote the average over events.

The covariance of $\varepsilon_2^2$ and $d_\perp$ is also normalized by the mean values instead of the standard deviations~\cite{Parida:2025eqv}, as follows,
\begin{equation}
\varepsilon_{02}=\frac{{\rm cov}(\varepsilon_2^2,d_\perp)}{\langle\varepsilon_2^2\rangle\langle d_\perp\rangle}.
\label{eq:eps02}
\end{equation}
Like the correlation coefficient, $\varepsilon_{02}$ does not depend on the constant factor in $S_\perp$.

\subsubsection{Final state}
\label{sec:obs_final}
\begin{figure}
  \centering
  \includegraphics[width=\columnwidth]{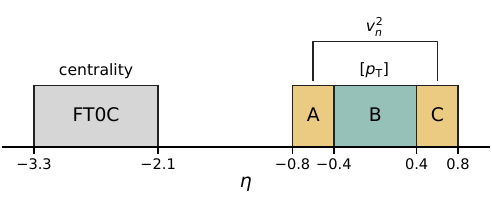}
  \caption{Pseudorapidity intervals used in this study. The flow is measured from the particles in subevents A and C, $\mpt$ from the particles in subevent B, and the centrality from the charged particles in the FT0C acceptance.}
  \label{fig:subevents}
\end{figure}

The flow coefficients are obtained from two-particle correlations with a pseudorapidity gap, $v_n\{2,|\Delta\eta|>1.4\}=\sqrt{\langle\langle\cos\big(n(\varphi_1-\varphi_2)\big)\rangle\rangle}$, where the average runs over all pairs with $|\Delta\eta|=|\eta_1-\eta_2|>1.4$. The double brackets denote the average over particle combinations within an event, followed by the average over events weighted by the number of combinations.

To suppress nonflow, $\rho(v_n^2,\mpt)$ is calculated with three subevents~\cite{Zhang:2021phk,ALICE:2021gxt}: A ($-0.8<\eta<-0.4$), B ($|\eta|<0.4$) and C ($0.4<\eta<0.8$). These intervals are shown in Fig.~\ref{fig:subevents}. The flow is measured from the particles in A and C, and $\mpt$ of Eq.~\eqref{eq:mpt} from the particles in B,
\begin{align}
\langle v_n^2\rangle &= \langle\langle\cos\big(n(\varphi_1^{A}-\varphi_2^{C})\big)\rangle\rangle,\nonumber\\
\langle v_n^4\rangle &= \langle\langle\cos\big(n(\varphi_1^{A}+\varphi_2^{A}-\varphi_3^{C}-\varphi_4^{C})\big)\rangle\rangle,\nonumber\\
{\rm cov}(v_n^2,\mpt) &= \langle\langle(p_{{\rm T},3}^{B}-\langle\mpt\rangle)\cos\big(n(\varphi_1^{A}-\varphi_2^{C})\big)\rangle\rangle,\nonumber\\
c_k &= \langle\langle(p_{{\rm T},1}^{B}-\langle\mpt\rangle)(p_{{\rm T},2}^{B}-\langle\mpt\rangle)\rangle\rangle.
\label{eq:3sub}
\end{align}
Here, the superscripts denote the subevent of each particle. The $\rho(v_n^2,\mpt)$ is then obtained from Eq.~\eqref{eq:rho}, with ${\rm cov}(v_n^2,\mpt)$ in the numerator and $c_k$, the dynamical $\pT$ fluctuation from pairs of distinct particles, in place of $\langle(\delta p_{\rm T})^2\rangle$. In each correlator, the mean $\langle\mpt\rangle$ is calculated with the same event weights as the correlator itself. The moments are first calculated in 1\%-wide FT0C intervals and then averaged over the intervals of a centrality class, weighted by the number of events, before $\rho(v_n^2,\mpt)$ is formed~\cite{ATLAS:2019pvn}. This removes the variation of $\langle v_n^2\rangle$ and $\langle\mpt\rangle$ with multiplicity across a wide centrality class from the covariance. Centrality classes in which ${\rm Var}(v_n^2)$ is not positive by at least one standard deviation~\cite{ATLAS:2019pvn}, or in which the statistical uncertainty of $\rho(v_n^2,\mpt)$ exceeds 0.1, are not shown.

The same covariance, as in Eq.~\eqref{eq:3sub}, is also normalized by the mean values instead of the standard deviations~\cite{Parida:2025eqv}, as follows,
\begin{equation}
v_{02}=\frac{{\rm cov}(v_2^2,\mpt)}{\langle v_2^2\rangle\langle\mpt\rangle}=\rho(v_2^2,\mpt)\,\frac{\sqrt{c_k}}{\langle\mpt\rangle}\,\frac{\sqrt{{\rm Var}(v_2^2)}}{\langle v_2^2\rangle},
\label{eq:v02}
\end{equation}
where ${\rm cov}(v_2^2,\mpt)$, $\langle v_2^2\rangle$, $c_k$ and ${\rm Var}(v_2^2)$ are those of Eq.~\eqref{eq:3sub}, and $\langle\mpt\rangle$ is the event average of $\mpt$ in subevent B, weighted by the number of particles in B. Unlike $\rho(v_2^2,\mpt)$, $v_{02}$ is defined also when ${\rm Var}(v_2^2)$ is not positive. Its statistical uncertainty is obtained by adding those of the covariance and of the two mean values in quadrature. The corresponding initial-state quantity is $\varepsilon_{02}$ of Eq.~\eqref{eq:eps02}.

Equation~\eqref{eq:v02} connects the two observables. The $\rho(v_2^2,\mpt)$ is normalized by the widths of the $v_2^2$ and $\mpt$ distributions and, thus, measures only how strongly the two quantities are correlated, independent of the size of their fluctuations. On the other hand, $v_{02}$ is normalized by the mean values, and it also carries the relative fluctuation of $\mpt$, $\sqrt{c_k}/\langle\mpt\rangle$, and that of $v_2^2$, $\sqrt{{\rm Var}(v_2^2)}/\langle v_2^2\rangle=\sqrt{1-v_2\{4\}^4/v_2\{2\}^4}$, where $v_2\{2\}^4=\langle v_2^2\rangle^2$ and $v_2\{4\}^4=2\langle v_2^2\rangle^2-\langle v_2^4\rangle$. The nuclear deformation can change both factors. In central collisions of deformed nuclei, the different overlap geometries of the body--body and tip--tip collisions reduce the correlation between $v_2^2$ and $\mpt$, and the random orientation of the nuclei also modifies the event-by-event distribution of $v_2^2$ and, hence, its relative fluctuation~\cite{Giacalone:2019pca,Jia:2021wbq}. Thus, the difference of $v_{02}$ between Ne--Ne and OO collisions contains both effects, and its comparison with the difference of $\rho(v_2^2,\mpt)$ shows whether the shape of $^{20}$Ne changes the correlation itself or the size of the fluctuations. The same holds for $\varepsilon_{02}$ and $\rho(\varepsilon_2^2,d_\perp)$ in the initial state.

\section{Results and discussion}
\label{sec:results}

\subsection{Anisotropic flow in OO and Ne--Ne collisions}
\label{sec:vn}

\begin{figure*}[t]
  \centering
  \includegraphics[width=\textwidth]{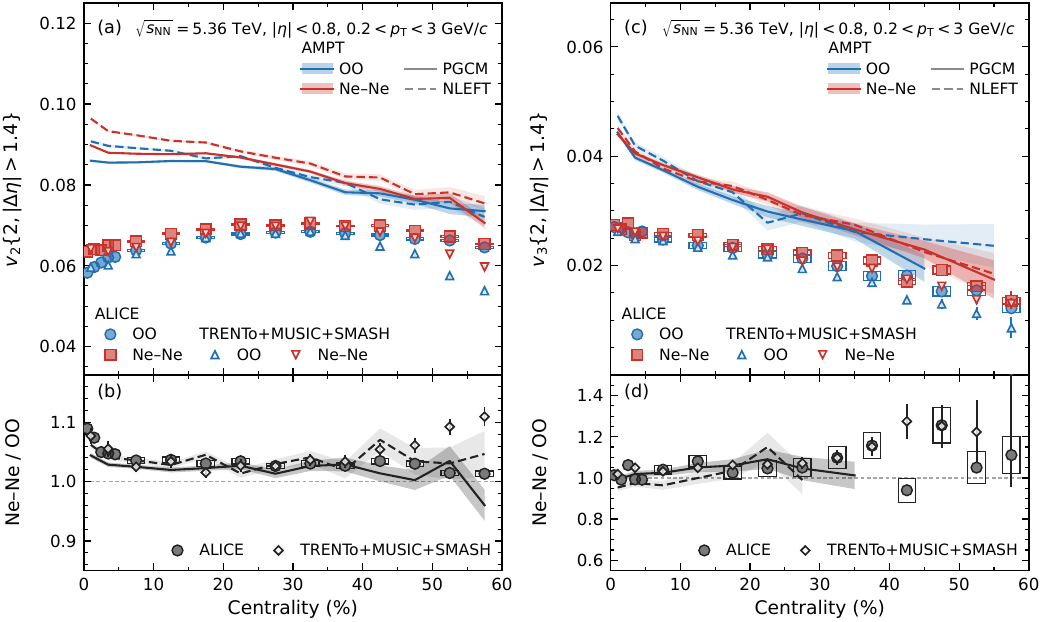}
  \caption{(a) $v_2\{2,|\Delta\eta|>1.4\}$ and (c) $v_3\{2,|\Delta\eta|>1.4\}$ as a function of FT0C centrality in OO and Ne--Ne collisions at $\sNN=5.36$~TeV, and (b, d) the Ne--Ne/OO ratio. ALICE data~\cite{ALICE:2025luc} (filled markers, systematic boxes) are compared with AMPT (PGCM solid, NLEFT dashed) and \TMS{} with PGCM nuclei (open markers). Model uncertainties are statistical.}
  \label{fig:vn}
\end{figure*}

Before the correlation with $\mpt$ is discussed, we compare the anisotropic flow from AMPT and \TMS{} with the ALICE measurements. Figure~\ref{fig:vn} shows $v_2\{2,|\Delta\eta|>1.4\}$ and $v_3\{2,|\Delta\eta|>1.4\}$ as a function of FT0C centrality in OO and Ne--Ne collisions at $\sNN=5.36$~TeV, and the lower panels show the Ne--Ne/OO ratio. In the data, $v_2$ increases from the most central towards mid-central collisions in both systems, and it is larger in Ne--Ne collisions throughout the centrality classes. The Ne--Ne/OO ratio is largest in the most central collisions and decreases towards mid-central collisions, where it remains slightly above unity. This is the expected effect of the elongated shape of $^{20}$Ne. In the most central collisions, the impact parameter gives almost no elliptic deformation of the overlap region, and the deformation of $^{20}$Ne contributes a large part of $\varepsilon_2$. As one moves towards mid-central collisions, the eccentricity from the collision geometry grows in both systems, and the relative contribution of the deformation becomes smaller. The $v_3$ ratio, on the other hand, is close to unity in central collisions.

\TMS{} describes $v_2$ and $v_3$ in both systems in central and mid-central collisions and underestimates them towards peripheral collisions. The predicted $v_2$ ratio from \TMS{} agrees with the experimental measurement in central and mid-central collisions, including its rise in the most central collisions, and overestimates it in peripheral collisions. AMPT, in contrast, overestimates both harmonics throughout the centrality classes, and the overestimation is larger for $v_3$ than for $v_2$. Moreover, the AMPT $v_2$ is nearly independent of centrality in central and mid-central collisions and does not show the rise seen in the data and in \TMS, which may reflect a decreasing response of $v_2$ to $\varepsilon_2$ towards peripheral collisions. The $v_2$ ratio in AMPT is smaller than that measured by ALICE, and slightly larger with NLEFT than with PGCM nuclei. However, AMPT reproduces the qualitative behavior of the $v_2$ ratio observed in ALICE data. The AMPT $v_3$ ratio is close to unity with PGCM nuclei, while NLEFT nuclei give a slightly smaller $v_3$ in central Ne--Ne than in OO collisions. Thus, AMPT does not describe the magnitude of the flow in light-ion collisions, but it partly captures the effect of the $^{20}$Ne shape on $v_2$. For this reason, we use AMPT for the difference between Ne--Ne and OO collisions rather than for the absolute values.

\subsection{Correlation between $v_2^2$ and $\mpt$}
\label{sec:rho}

\begin{figure*}[t]
  \centering
  \includegraphics[width=\textwidth]{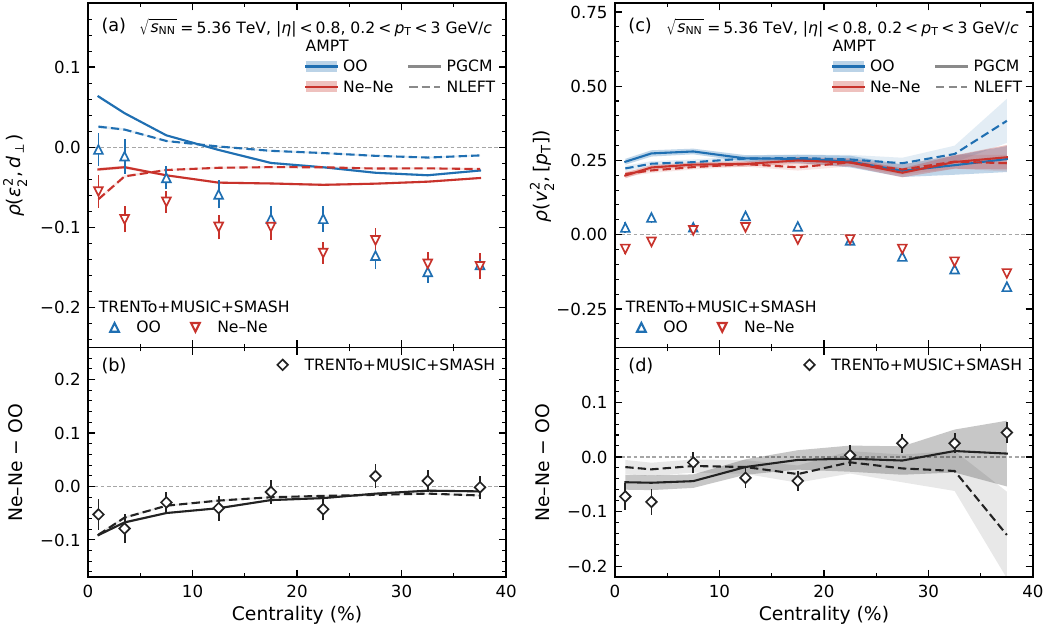}
  \caption{(a) $\rho(\varepsilon_2^2,d_\perp)$ and (c) $\rho(v_2^2,\mpt)$ as a function of FT0C centrality in OO and Ne--Ne collisions at $\sNN=5.36$~TeV, and (b, d) the difference Ne--Ne $-$ OO, from AMPT (bands) and \TMS{} (markers) with PGCM nuclei. The dashed lines show AMPT with NLEFT nuclei. Uncertainties are statistical.}
  \label{fig:rho}
\end{figure*}

Figure~\ref{fig:rho}(a) shows the initial-state estimator $\rho(\varepsilon_2^2,d_\perp)$ as a function of FT0C centrality in OO and Ne--Ne collisions, and Fig.~\ref{fig:rho}(b) shows the difference Ne--Ne $-$ OO. In AMPT with PGCM nuclei, $\rho(\varepsilon_2^2,d_\perp)$ is positive in central OO collisions and decreases towards mid-central collisions, where it becomes negative. In Ne--Ne collisions, it is negative throughout the centrality classes. The difference Ne--Ne $-$ OO is largest in magnitude in the most central collisions and approaches zero towards mid-central collisions. This is what one expects from a prolate nucleus. In central Ne--Ne collisions, the body--body collisions produce an elongated overlap region with a large $\varepsilon_2$ and a small $d_\perp$, while the tip--tip collisions produce a compact and nearly circular overlap region with a small $\varepsilon_2$ and a large $d_\perp$. The random orientation of $^{20}$Ne adds an anticorrelation between $\varepsilon_2^2$ and $d_\perp$, which is absent for $^{16}$O without a sizeable quadrupole deformation. With increasing impact parameter, the shape of the overlap region is determined more by the impact parameter than by the orientation of the nuclei, and the difference vanishes. With NLEFT nuclei, $\rho(\varepsilon_2^2,d_\perp)$ is smaller in central OO collisions and more negative in the most central Ne--Ne collisions than with PGCM nuclei, so that the difference between the two systems is nearly the same as with PGCM nuclei in the most central collisions. In \TMS, $\rho(\varepsilon_2^2,d_\perp)$ lies below the AMPT values and is negative in both systems in mid-central collisions. The two models use the same nuclear configurations, but they determine the participant nucleons differently and sample different initial geometries (e.g., $N_{\rm part}$) at a fixed FT0C multiplicity, which changes the correlation within a centrality class. Nevertheless, the Ne--Ne $-$ OO difference in \TMS{} is negative in central collisions and is consistent with the AMPT difference within the statistical uncertainties. The initial-state effect of the $^{20}$Ne shape is of similar size in the two models.

Figure~\ref{fig:rho}(c) shows $\rho(v_2^2,\mpt)$ in the final state, where the two models differ strongly. In AMPT, $\rho(v_2^2,\mpt)$ is large and positive in both systems and depends only weakly on centrality. AMPT describes the centrality dependence of the measured $\rho(v_2^2,\mpt)$ in Pb--Pb collisions (Appendix~\ref{app:pbpb}). In \TMS, it is close to zero in central collisions, with small positive values in OO and small negative values in Ne--Ne collisions, and becomes negative in both systems towards mid-central collisions. The \TMS{} results follow the centrality dependence of $\rho(\varepsilon_2^2,d_\perp)$ in Fig.~\ref{fig:rho}(a). This is expected in hydrodynamics, where $v_2$ is driven by $\varepsilon_2$ and, at a fixed multiplicity, $\mpt$ is driven by the compactness of the initial state~\cite{Bozek:2012fw,Bozek:2020drh}, so that $\rho(v_2^2,\mpt)$ inherits the initial-state correlation. However, except in the most central collisions, $\rho(v_2^2,\mpt)$ lies above $\rho(\varepsilon_2^2,d_\perp)$ in both systems up to about 35\% centrality. In TRENTo, the entropy density also fluctuates through the nucleon substructure and the fluctuating weights of the participants, and $\varepsilon_2$ and $d_\perp$ of the participant nucleons are only approximate estimators of $v_2$ and $\mpt$ of an event. In AMPT, on the other hand, $\rho(v_2^2,\mpt)$ is large and positive also in the centrality classes where $\rho(\varepsilon_2^2,d_\perp)$ is negative. Most of the AMPT correlation between $v_2^2$ and $\mpt$ is, therefore, not inherited from the participant geometry but develops during the evolution. This suggests that $v_2$ and $\mpt$ in AMPT respond to a common source other than the initial geometry. One possible source is the number of parton scatterings, which fluctuates from event to event at a fixed FT0C multiplicity. With only a few scatterings per parton, $v_2$ in a transport model grows with the number of scatterings, and an event with more scatterings also develops a stronger radial expansion and, hence, a larger $\mpt$. This would correlate $v_2^2$ and $\mpt$ positively, independent of the initial geometry. A measurement of $\rho(v_2^2,\mpt)$ in central OO collisions can distinguish between these two descriptions of the collective expansion in light-ion collisions.

Despite these different baselines, both models give a lower $\rho(v_2^2,\mpt)$ in central Ne--Ne collisions than in OO collisions, as shown in Fig.~\ref{fig:rho}(d). In AMPT with PGCM nuclear configurations, the difference in this correlation between Ne--Ne and OO is negative in central collisions and vanishes towards mid-central collisions, following the initial-state difference in Fig.~\ref{fig:rho}(b). In the 0--2\% and 2--5\% central classes, the difference is about $-0.05$, which is smaller in magnitude than the initial-state difference and is attributed to the deformed shape of $^{20}$Ne. Although the overall correlation in AMPT does not come from the participant geometry, the additional anticorrelation from the body--body and tip--tip collisions persists through the evolution of the system and reduces $\rho(v_2^2,\mpt)$ in central Ne--Ne collisions as compared to that in OO collisions. In \TMS, the difference is also negative in the 0--2\% and 2--5\% classes, with a significance of about three standard deviations in each class, and agrees with the AMPT values within the statistical uncertainties. From 5\% to 25\% centrality, the \TMS{} difference is negative or consistent with zero, and it is positive in the 25--40\% centrality range. This positive difference is attributed to the different multiplicities of the two systems. In the same centrality class, Ne--Ne collisions produce more charged particles than OO collisions, and beyond 20\% centrality, $\rho(v_2^2,\mpt)$ in \TMS{} decreases with decreasing multiplicity in both systems. For example, Ne--Ne collisions in the 30--35\% class have the same mean multiplicity as OO collisions in the 20--30\% class, and between these two classes, $\rho(v_2^2,\mpt)$ is lower in Ne--Ne than in OO collisions. The two models, which give very different $\rho(v_2^2,\mpt)$ in OO collisions, give a similar reduction of $\rho(v_2^2,\mpt)$ in central Ne--Ne collisions. Much of the model dependence cancels in the difference between the two systems, as expected for two nuclei of similar size~\cite{Giacalone:2024luz}, and the difference reflects the shape of $^{20}$Ne.

With NLEFT nuclei, the AMPT difference of $\rho(v_2^2,\mpt)$ between Ne--Ne and OO collisions tends to be smaller in central collisions, while the initial-state difference is nearly the same as with PGCM nuclei. A comparison of the two configurations in Fig.~\ref{fig:rho}(c) shows that this tendency comes mainly from OO collisions. In central OO collisions, $\rho(v_2^2,\mpt)$ tends to be smaller with NLEFT nuclei, as does $\rho(\varepsilon_2^2,d_\perp)$ in Fig.~\ref{fig:rho}(a), whereas in central Ne--Ne collisions the two configurations give similar values. However, the differences of $\rho(v_2^2,\mpt)$ between Ne--Ne and OO collisions with PGCM and NLEFT nuclei agree within two standard deviations in each centrality class. The reduction of $\rho(v_2^2,\mpt)$ in central Ne--Ne collisions relative to OO collisions is, therefore, robust against the choice of the {\it ab initio} nuclear configurations at the present statistical precision. Since this reduction is defined with respect to OO collisions, it can also depend on the structure of $^{16}$O, which affects the correlation between the shape and the size of the overlap region even without a sizeable quadrupole deformation~\cite{YuanyuanWang:2024sgp,Zhang:2024vkh}. The spread between the PGCM and NLEFT results gives an estimate of this nuclear-structure uncertainty.

\subsection{Normalization by the mean values}
\label{sec:v02res}

\begin{figure*}[t]
  \centering
  \includegraphics[width=\textwidth]{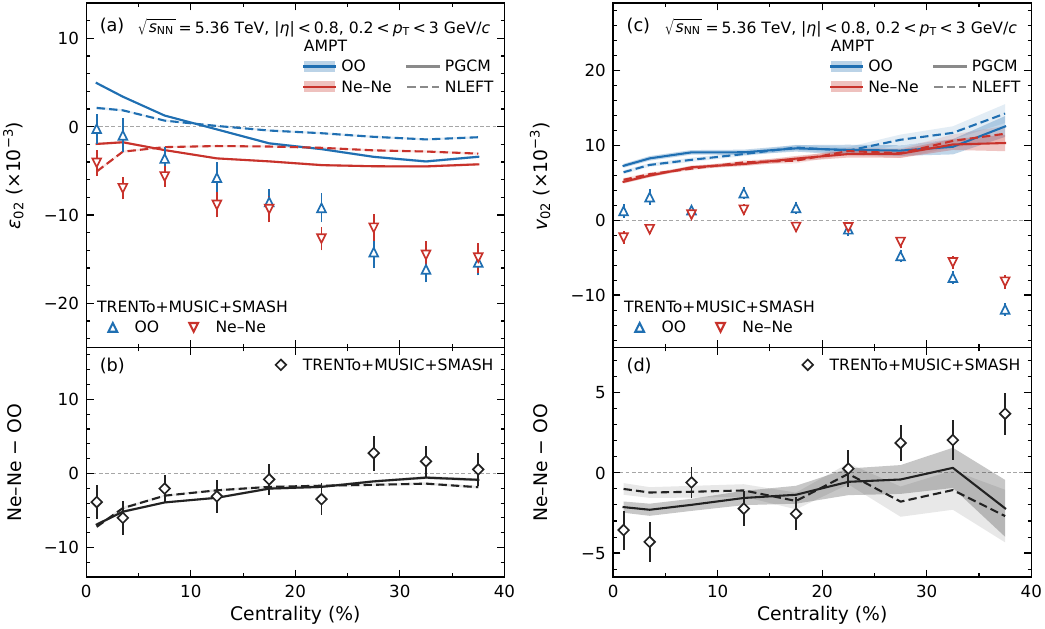}
  \caption{(a) $\varepsilon_{02}$ and (c) $v_{02}$ as a function of FT0C centrality in OO and Ne--Ne collisions at $\sNN=5.36$~TeV, and (b, d) the difference Ne--Ne $-$ OO, from AMPT (bands) and \TMS{} (markers) with PGCM nuclei. The dashed lines show AMPT with NLEFT nuclei. Uncertainties are statistical.}
  \label{fig:v02}
\end{figure*}

Figure~\ref{fig:v02} shows the covariances normalized by the mean values, $\varepsilon_{02}$ in the initial state and $v_{02}$ in the final state, as a function of FT0C centrality in OO and Ne--Ne collisions. In both systems, $\varepsilon_{02}$ shows the same features as $\rho(\varepsilon_2^2,d_\perp)$. In AMPT, $\varepsilon_{02}$ is positive in central OO collisions and becomes negative towards mid-central OO collisions, whereas it is negative in Ne--Ne collisions throughout the centrality classes. The Ne--Ne $-$ OO difference of $\varepsilon_{02}$ is largest in magnitude in the most central collisions and approaches zero towards mid-central collisions, nearly the same for PGCM and NLEFT nuclei. In \TMS, the Ne--Ne $-$ OO difference of $\varepsilon_{02}$ is also negative in central collisions. Since the normalization is positive, $\varepsilon_{02}$ has the sign of the covariance in each system, and the two initial-state quantities show the same qualitative dependence on the shape of $^{20}$Ne.

In the final state, $v_{02}$ from AMPT is positive in both OO and Ne--Ne collisions and increases from central towards peripheral collisions in both systems. Unlike $\rho(v_2^2,\mpt)$, which in AMPT depends only weakly on centrality in both systems, $v_{02}$ increases towards peripheral collisions because the relative $\mpt$ fluctuation, $\sqrt{c_k}/\langle\mpt\rangle$, becomes larger as the multiplicity decreases. The $v_{02}$ is smaller in Ne--Ne than in OO collisions over a wider centrality range than $\rho(v_2^2,\mpt)$, and in central collisions, its relative decrease from OO to Ne--Ne collisions is also larger than that of $\rho(v_2^2,\mpt)$. According to Eq.~\eqref{eq:v02}, this additional difference between the two systems comes from the relative fluctuations of $\mpt$ and $v_2^2$. We find that, in AMPT, $\sqrt{c_k}/\langle\mpt\rangle$ is smaller in Ne--Ne collisions than in OO collisions by a nearly constant fraction in all centrality classes. This is a system-size effect. In the same centrality class, Ne--Ne collisions produce more particles from a larger number of sources than OO collisions, which reduces the relative $\mpt$ fluctuation, and it is not related to the shape of $^{20}$Ne. The relative fluctuation of $v_2^2$, $\sqrt{{\rm Var}(v_2^2)}/\langle v_2^2\rangle$, is nearly the same in OO and Ne--Ne collisions. As a result, in central collisions, the smaller $v_{02}$ in Ne--Ne collisions than in OO collisions comes mostly from the reduction of the correlation itself, while in mid-central collisions, where $\rho(v_2^2,\mpt)$ is nearly the same in both systems, the remaining Ne--Ne $-$ OO difference of $v_{02}$ comes from the smaller $\mpt$ fluctuations in Ne--Ne collisions. With NLEFT nuclei, the Ne--Ne $-$ OO difference of $v_{02}$ tends to be smaller, as for $\rho(v_2^2,\mpt)$. In \TMS, $v_{02}$ follows $\rho(v_2^2,\mpt)$ in both systems: it is close to zero in central and negative in mid-central OO and Ne--Ne collisions, and its Ne--Ne $-$ OO difference is negative in the 0--2\% and 2--5\% classes, with a significance of about three standard deviations in each class. Therefore, $\rho(v_2^2,\mpt)$, which is normalized by the widths of the distributions, is the cleaner probe of the shape of $^{20}$Ne, whereas $v_{02}$ mixes the deformation effect with the system-size dependence of the $\mpt$ fluctuations.

\section{Summary}
\label{sec:summary}

In summary, we have studied the correlation between the elliptic flow and the event-by-event mean transverse momentum, $\rho(v_2^2,\mpt)$, in OO and Ne--Ne collisions at $\sNN=5.36$~TeV using AMPT and \TMS{} with the PGCM configurations of $^{16}$O and $^{20}$Ne. \TMS{} describes the measured $v_2$ and $v_3$ in central and mid-central OO and Ne--Ne collisions and reproduces the measured Ne--Ne/OO ratio of $v_2$ in the same centrality range. AMPT overestimates the flow, but it still gives a larger $v_2$ in central Ne--Ne collisions than in OO collisions. The two models, however, give very different $\rho(v_2^2,\mpt)$ in both systems. In \TMS, it is close to zero in central collisions and follows the initial-state estimator $\rho(\varepsilon_2^2,d_\perp)$, whereas in AMPT it is large and positive in all centrality classes and develops mostly during the evolution. A measurement in central OO collisions can, thus, distinguish between these two pictures of the collective expansion in light-ion collisions.

Despite these different baselines, both models give a lower $\rho(v_2^2,\mpt)$ in central Ne--Ne collisions than in OO collisions, by a similar amount as with PGCM nuclei, along with a lower $\rho(\varepsilon_2^2,d_\perp)$ in the initial state. We attribute this to the body--body and tip--tip collisions of the deformed $^{20}$Ne. To study the dependence on the nuclear structure input, we have also used the NLEFT configurations in AMPT, and they give a similar reduction of the correlation in Ne--Ne relative to OO collisions. At the same time, $\rho(v_2^2,\mpt)$ in central OO collisions tends to be smaller with NLEFT nuclei, which suggests that the structure of $^{16}$O, which serves as the reference, can also affect the difference of $\rho(v_2^2,\mpt)$ between Ne--Ne and OO collisions. The covariance normalized by the mean values, $v_{02}$, shows a larger decrease from OO to Ne--Ne collisions, but it also contains the system-size dependence of the $\mpt$ fluctuations, which are smaller in Ne--Ne collisions. Thus, $\rho(v_2^2,\mpt)$ is the cleaner probe of the shape of $^{20}$Ne.

These results address the two questions raised in the introduction. First, the effect of the $^{20}$Ne shape on $\rho(v_2^2,\mpt)$ in central collisions is similar for parton transport and viscous hydrodynamics within the statistical uncertainties, although the two descriptions of the collective expansion give very different values in each system. The difference between Ne--Ne and OO collisions is, therefore, sensitive mainly to the nuclear shape, whereas the value in OO collisions is sensitive to the collective expansion, which is not as well understood in small systems as in Pb--Pb collisions. Second, the reduction of $\rho(v_2^2,\mpt)$ in the most central collisions is about 0.05--0.08 with PGCM nuclei and tends to be smaller with NLEFT nuclei. It can, thus, be observed if $\rho(v_2^2,\mpt)$ is measured in central OO and Ne--Ne collisions with an absolute uncertainty well below 0.05. Such a measurement with the light-ion data recorded at the LHC would test the shape of $^{20}$Ne from low-energy nuclear structure calculations in high-energy collisions.

\section*{Acknowledgements}
SP and GGB gratefully acknowledge the Hungarian National Research, Development and Innovation Office (NKFIH) under Contract No. NKFIH NKKP ADVANCED\_25 K153456, 2025-1.1.5-NEMZ\_KI-2025-00005, 2024-1.2.5-TET-2024-00022, and FuSe COST action CA241011. AMKR acknowledges the doctoral fellowship from the DST INSPIRE program of the Government of India. The authors acknowledge Wigner Scientific Computing Laboratory (WSCLAB) and the HUN-REN Cloud infrastructure~\cite{Heder:2022} (\url{https://science-cloud.hu/}) within the project \textit{``Particle Production, Nuclear Geometry in High Energy Collisions''} for providing computational resources used in this work. The authors gratefully acknowledge the MoU between IIT Indore and Wigner Research Centre for Physics (WRCP), Hungary, for the techno-scientific international cooperation.

\appendix

\section{AMPT in Pb--Pb collisions}
\label{app:pbpb}

\begin{figure}
  \centering
  \includegraphics[width=\columnwidth]{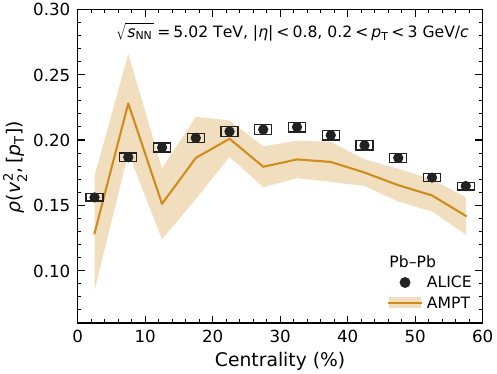}
  \caption{$\rho(v_2^2,\mpt)$ in Pb--Pb collisions at $\sNN=5.02$~TeV from ALICE~\cite{ALICE:2021gxt} and AMPT. The AMPT centrality is defined by the impact parameter. Data: statistical bars and systematic boxes; AMPT: statistical band.}
  \label{fig:pbpb}
\end{figure}

Figure~\ref{fig:pbpb} shows $\rho(v_2^2,\mpt)$ as a function of centrality in Pb--Pb collisions at $\sNN=5.02$~TeV from AMPT, compared with the ALICE measurement~\cite{ALICE:2021gxt}. The kinematic selection and the three-subevent method are the same as for OO and Ne--Ne collisions. We use $3.1\times10^5$ AMPT events in the string-melting mode, generated in impact-parameter ranges that cover the 0--60\% centrality interval, and the centrality is defined by the impact-parameter ranges of a Monte Carlo Glauber calculation~\cite{Loizides:2017ack}. AMPT describes the magnitude of the measured correlation. In mid-central and peripheral collisions, it lies slightly below the data and follows the decrease of $\rho(v_2^2,\mpt)$ towards peripheral collisions. In central collisions, the AMPT uncertainties are large, and the model agrees with the data within these uncertainties.

\bibliographystyle{apsrev4-2}
\bibliography{refs}

\end{document}